\documentclass[twocolumn]{aastex631}

\graphicspath{{./}{figures/}}
\usepackage{amsmath}
\usepackage{threeparttable}
\usepackage{graphicx}        
\usepackage{CJK}
\usepackage{tablefootnote}

\newcommand\sref[1]{\hyperref[#1]{\S~\ref*{#1}}}
\newcommand\fref[1]{\hyperref[#1]{Fig.~\ref*{#1}}}
\newcommand\Eqref[1]{Eq.~(\hyperref[#1]{\ref*{#1}})}
\newcommand\eeqref[1]{Eq.~\hyperref[#1]{\ref*{#1}}}
\newcommand\tref[1]{\hyperref[#1]{Table~\ref*{#1}}}
\newcommand\aref[1]{\hyperref[#1]{Appendix~\ref*{#1}}}

\usepackage{xcolor}
\newcommand{\mrtext}[1]{\textcolor{black}{#1}}

\shorttitle{TeV Emission from the galactic bubbles}
\shortauthors{Roy}

\begin{document}
\begin{CJK}{UTF8}{mj}
\title{Prediction of TeV $\gamma$-ray Emission from galactic bubbles}

\correspondingauthor{Manami Roy}
\email{roy.516@osu.edu}
\author[0000-0001-9567-8807]{Manami Roy}
\affiliation{Center for Cosmology and Astro-Particle Physics, The Ohio State University, 191 W. Woodruff Avenue, Columbus, OH 43210, USA}
\affiliation{Department of Astronomy, The Ohio State University, 140 W. 18th Ave., Columbus, OH 43210, USA}
\affiliation{Department of Physics, The Ohio State University, 191 West Woodruff Ave., Columbus, OH 43210, USA}

\begin{abstract}
Large-scale, feedback-driven bubbles are ubiquitous features of disk galaxies and massive elliptical galaxies, yet their role as multi-kiloparsec cosmic-ray (CR) accelerators remains largely unconstrained. Using shock parameters derived for the South-Eastern eROSITA bubble obtained by \cite{Churazov2026}, we investigate relativistic CR electron acceleration and non-thermal transport at expanding bubble forward shocks ($v_{\mathrm{sh}} \sim 700\text{ km s}^{-1}$). By solving the 1-D steady-state transport equation with energy-dependent diffusion and radiative cooling, we find that diffusive shock acceleration can energize electrons up to $\sim 20\text{ TeV}$. Inverse Compton scattering by these electrons produces non-thermal $\gamma$-ray emission extending into the TeV band, where fast radiative cooling dominates over spatial escape. The predicted volume-averaged spectrum aligns with the Fermi-bubble and HAWC upper limits around TeV energies. Furthermore, because multi-TeV electrons cool before escaping, their emission is confined to a thin rim $\lesssim1$kpc behind the shock front, enhancing limb brightness. We conclude that this TeV shell can be a prime observational signature to test diffuse shock acceleration of cosmic rays in these feedback-driven bubbles and presents a promising morphological target for the CTAO-South.
\end{abstract}

\keywords{Galaxy: evolution --- Galaxy: halo --- (ISM:) cosmic rays}

\section{Introduction}
\label{S:intro}
Galactic bubbles are everywhere in the Universe, and our own Galaxy is no exception. Recent observational and theoretical advances have established that large-scale, feedback-driven bubbles are fundamental features of disk galaxies. In our own Milky Way (MW), giant biconical structures extend several kiloparsecs into the circumgalactic medium (CGM, \citealt{Tumlinson2017}). The Fermi bubbles, discovered using \textit{Fermi}-LAT $1\text{--}100\text{ GeV}$ data, extend $7\text{--}8\text{ kpc}$ above and below the Galactic plane with a total $\gamma$-ray luminosity of $\approx 4 \times 10^{37}\text{ erg s}^{-1}$ \citep{Su2010, Ackermann2014}. These structures spatially coincide with the even larger eROSITA bubbles discovered in soft X-rays ($0.1\text{--}2.4\text{ keV}$) by \textit{SRG}/eROSITA \citep{Predehl2020}. Extending up to $\sim 14\text{ kpc}$, the eROSITA bubbles have a total thermal energy content of $\sim 10^{56}\text{ erg}$ and an X-ray luminosity of $\sim 10^{39}\text{ erg s}^{-1}$ \citep{Predehl2020, Gupta2023}. Recent detailed spectral analyses of the South-Eastern shell of the eROSITA bubbles demonstrate that its boundary is well described as a propagating forward shock ($v_{\mathrm{sh}} \sim 700\text{ km s}^{-1}$), driven by a transient energy injection rate of $\sim 10^{42}\text{ erg s}^{-1}$ over a timescale of several Myrs \citep{Churazov2026}.

Compelling evidence suggests that such bubble structures are not unique to the MW, but represent a common byproduct of galactic feedback in disk galaxies. Stacked \textit{Chandra} observations of 93 nearby disk galaxies by \cite{Sacchi2025} revealed diffuse, soft ($0.3\text{--}2\text{ keV}$) X-ray emission extending up to $14\text{ kpc}$ into the CGM, with a total luminosity of $(4.2 \pm 0.7) \times 10^{39}\text{ erg s}^{-1}$. Azimuthal profile analyses of this stacked sample reveal a clear surface brightness enhancement along the galactic minor axis, strongly indicating the ubiquitous presence of collimated, bubble-like galactic outflows. These findings align with modern cosmological galaxy formation simulations; for example, high-resolution TNG50 simulations predict that a significant fraction of MW-mass disk galaxies host large-scale X-ray bubbles of sizes of a few kpc to tens of kpc in height, driven by kinetic feedback from central supermassive black holes (SMBHs) accreting at low Eddington ratios \citep{Pillepich2021}. Similarly, the EAGLE simulations predict anisotropic CGM outflows extending to even larger galactocentric radii ($\sim 40\text{--}60\text{ kpc}$) \citep{Nica2022}.

While small-scale outflows ($\sim \text{a few kpc}$) driven by Type Ia supernovae or active central bulges have been resolved in lower-mass disk galaxies like M31 \citep{Bogdan2008} and M104 \citep{Li2011}, larger X-ray cavities and radio-lobe bubbles are routinely observed around massive ellipticals \citep[e.g.,][]{Bogdan2014, Randall2015, Ubertosi2025}. Despite their ubiquity, the primary energy driver of galactic-scale bubbles, whether driven by nuclear starburst-driven superwinds or central SMBH activity, remains an active area of debate.

Regardless of the underlying energy source, the forward shocks bounding these giant bubbles serve as extended ($\sim \text{multi-kpc}$) acceleration sites for non-thermal cosmic-ray (CR) particles. In this paper, we investigate the acceleration and transport of CR electrons at the expanding forward shock of Galactic and extra-galactic bubbles. By solving the 1D steady-state transport equation incorporating spatial advection, energy-dependent diffusion, and continuous radiative losses, we model the primary CR electron spectrum and evaluate its observable Inverse Compton $\gamma$-ray emission extending up to the Very High Energy (VHE; $\sim \text{TeV}$) regime.

The remainder of this paper is structured as follows. In Section~\ref{sec:energetics}, we detail the energetics of cosmic rays and the mechanisms governing their non-thermal $\gamma$-ray emission. In Section~\ref{sec:model_results}, we present our 1D transport model incorporating spatial advection, energy-dependent diffusion, and radiative losses, and evaluate the resulting high-energy $\gamma$-ray emission. Finally, in Section~\ref{sec:conclusions}, we summarize our main conclusions with a short discussion.

\section{Shock-acceleration of Cosmic Ray Electrons From  Bubble:}
\label{sec:energetics}
\subsection{Maximum Energy of Primary Cosmic-Ray Electrons}
We estimate the maximum energy of accelerated particles in the shocks of these bubbles using diffusive shock acceleration (DSA). The acceleration timescale is given by
\begin{equation}
t_{\rm acc} \sim \frac{20}{3} \frac{\eta r_L c}{v_{\rm sh}^2},
\end{equation}
with a shock compression factor of $r=4$ and where $r_L = E/(eB)$ is the Larmor radius, $v_s$ is the shock velocity, and $\eta \ge 1$ parametrizes the diffusion efficiency (with $\eta = 1$ corresponding to Bohm diffusion).

Acceleration proceeds until the acceleration time exceeds the shortest of the
radiative-cooling, age and escape times,
\begin{equation}
  t_{\rm acc}(E_{\max}) = \min\big[t_{\rm cool}(E_{\max}),\,t_{\rm age},\,t_{\rm esc}(E_{\max})\big] .
  \label{eq:Emax_cond}
\end{equation}
For electrons, the radiative limit is the most restrictive,%
\footnote{For our fiducial parameters, $t_{\rm acc}=t_{\rm cool}$ gives
$E_{\max}\simeq20$~TeV, at which $t_{\rm cool}\simeq0.03-0.05$~Myr, much shorter than
$t_{\rm age}\simeq7.0$~Myr; the age- and escape-limited energies are in
$\approx$ 3-4 PeV range.}
So, $t_{\rm acc}(E_{\max}) = t_{\rm cool}(E_{\max})$.

The combined cooling time due to synchrotron and inverse Compton processes by magnetic and radiation field of energy densities $ U_{\rm B}$ and U$_{\rm rad}$, respectively, is
\begin{equation}
t_{\rm cool} = \frac{3 m_e c}{4 \sigma_T \gamma (U_B + U_{\rm rad})}.
\end{equation}

Therefore, solving for $E_{\max,e}$ gives
\begin{equation}
E_{\max,e} \approx m_e c\, v_{\rm sh}
  \left(\frac{9\,eB}{80\,\sigma_{\rm T}(U_B+U_{\rm rad})\,\eta}\right)^{1/2} .
\end{equation}

The radiation energy density for the CMB is 0.26 eV/cc.
We can write the magnetic field energy density of the shock as a function of shock property for typical eROSITA bubble parameters (velocity, $v_{\rm sh} \sim 700\,{\rm km\,s^{-1}}$, radius $R \sim 7$ kpc, and kinetic lumninosity of $10^{41}$ erg/s) as demonstrated by \citealt{Churazov2026} \footnote{It is consistent with $\rho v_{\rm sh}^2 R^3/t \sim 10^{41}\ \mathrm{erg\,s^{-1}}$ for typical eROSITA bubble parameters (R=7.0 kpc, t=7.0 Myr, $v_{\rm sh}$= 700 km/s and  n=$3\times10^{-4}$/cc). For the eROSITA bubbles, the kinetic luminosity can also be related to the star-formation-driven feedback as
\begin{equation}
L_K \sim \epsilon_{\rm mech} \, \dot{E}_{\rm SN}
\approx \epsilon_{\rm mech} \times 3\times 10^{41}\ \mathrm{erg\, s^{-1}}\frac{\mathrm{SFR}}{(M_\odot/yr)},
\end{equation}
considering 1 SN per 100 years, where $\epsilon_{\rm mech}$ is the efficiency of converting supernova energy into kinetic energy. 
For a Milky Way-like star formation rate $\mathrm{SFR} \sim 1\,\mathrm{M_\odot\,yr^{-1}}$ and $\epsilon_{\rm mech} \sim 0.3$, this yields
$L_K \sim 10^{41}\ \mathrm{erg\,s^{-1}}$, consistent with typical eROSITA shock energetics.},   
\begin{align}
U_B \approx 0.2\ \mathrm{eV\,cm^{-3}} 
&\times \left(\frac{\zeta_B}{0.1}\right)
\left(\frac{L_K}{10^{41}\ \mathrm{erg\,s^{-1}}}\right) \nonumber \\ 
&\times \left(\frac{R}{7\ \mathrm{kpc}}\right)^{-2}
\left(\frac{v_{\rm sh}}{700\ \mathrm{km\,s^{-1}}}\right)^{-1},
\end{align}
where $\zeta_B$ is the fraction of the kinetic energy of the shock that goes to magnetic energy. The corresponding magnetic field in the shock is 
\begin{align}
B \approx 2.8\ \mu{\rm G} 
&\times \left(\frac{\zeta_B}{0.1}\right)^{1/2}
\left(\frac{L_K}{10^{41}\ \mathrm{erg\,s^{-1}}}\right)^{1/2} \nonumber \\
&\times \left(\frac{R}{7\ \mathrm{kpc}}\right)^{-1}
\left(\frac{v_{\rm sh}}{700\ \mathrm{km\,s^{-1}}}\right)^{-1/2}. 
\end{align}


Therefore, 
\begin{align}
E_{\max,e} &\approx 21\ \mathrm{TeV}
\left(\frac{v_{\rm sh}}{700\ \mathrm{km\,s^{-1}}}\right)
\left(\frac{B}{2.8\ \mu\mathrm{G}}\right)^{1/2} \nonumber \\
&\times
\left(\frac{U_B + U_{\rm rad}}{0.46\ \mathrm{eV\,cm^{-3}}}\right)^{-1/2}
\left(\frac{\eta}{1}\right)^{-1/2}.
\end{align}
Therefore, the eROSITA bubble-like shock can accelerate multi-TeV CR electrons (CRes) by DSA, as shown by the intersection of acceleration time and cooling time in Figure \ref{fig:timescale}.

\subsection{Photon Energies from Inverse Compton and Synchrotron Interaction of Cosmic-Ray Electrons}
In this section, we estimate the characteristic photon energies produced by these TeV CRes. To relate the emitted photon energy to the parent CRes, we adopt the following approximate expressions:
\begin{eqnarray}
E_{\rm CR,IC} &=& 1.5\,E_\gamma 
+ 0.44\,{\rm TeV}\,
\sqrt{
\frac{E_\gamma}{\rm TeV}
\left(\frac{E_{\gamma,i}}{\rm eV}\right)^{-1}
+ \left(\frac{E_\gamma}{\rm TeV}\right)^2
} \nonumber
\end{eqnarray}
which corresponds to inverse Compton emission, which is constructed to smoothly interpolate between the Thomson and Klein--Nishina regimes \citep{Blumenthal70a}. 

For IC scattering, we consider the cosmic microwave background (CMB). For CRe with energy $E_e = 20\,\mathrm{TeV}$, the resulting IC emission produces photons with energies of $\sim 1 \,\mathrm{TeV}$. 
These estimates indicate that this population of high-energy multi-TeV CRes can produce TeV $\gamma$-rays via IC scattering from the eROSITA bubble-like shocks. 

\begin{figure}
    \centering
    \includegraphics[width=\linewidth]{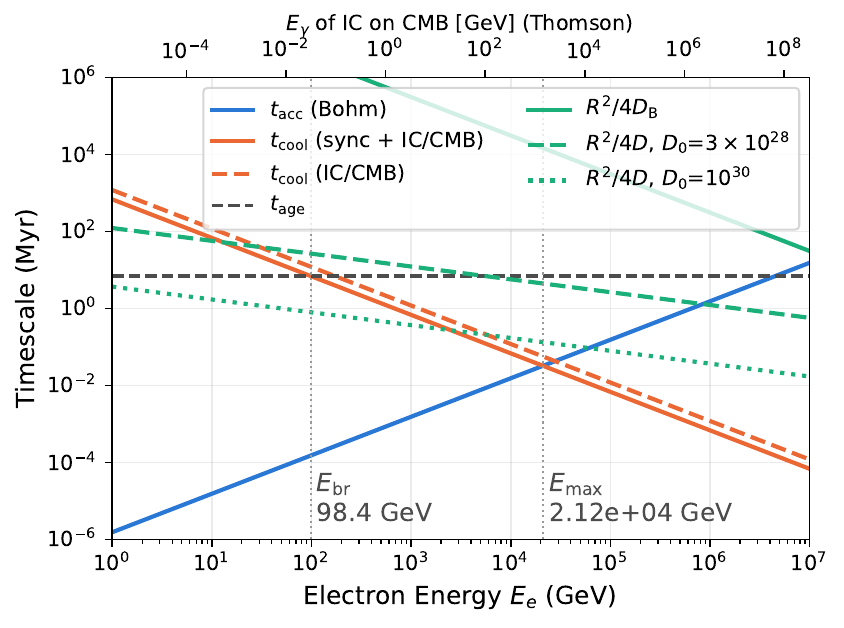}
    \caption{Different time-scales variation with CR electron energies with the typical shock parameters \citep{Churazov2026}. Vertical line at 98.4 GeV denotes $E_{\rm br}=1/(b_0t_{\rm age})$, the cooling-break energy, which sets the maximum energy the accelerated electrons can be cooled down to. Vertical line at 21 TeV denotes the maximum energy of electrons that can be accelerated by the shock.}
    \label{fig:timescale}
\end{figure}

For electrons with $E_e \sim 20\,\mathrm{TeV}$ scattering off the CMB, the Klein--Nishina transition is determined by the parameter $\gamma \epsilon_{\rm CMB}/(m_e c^2)$. Using $\gamma \approx E_e/(m_e c^2)$ and $\epsilon_{\rm CMB} \simeq 6\times10^{-4}\,\mathrm{eV}$, we obtain
\begin{equation}
\frac{\gamma \epsilon_{\rm CMB}}{m_e c^2}
\simeq
\frac{(20\,\mathrm{TeV}/m_e c^2)\,\epsilon_{\rm CMB}}{m_e c^2} \ll 1.
\end{equation}
Thus, $20\,\mathrm{TeV}$ electrons scattering CMB photons remain well within the Thomson regime, and Klein--Nishina suppression is negligible. Therefore, we perform our IC calculation below in the Thomson regime with CMB photons. We show the $\gamma-$ray energies for CMB IC scattering in Thomson regime in the top X-axis of Figure \ref{fig:timescale}, corresponding to electron energies in the bottom X-axis.

\section{Leptonic Emission Model}
\label{sec:model_results}

We describe the population of non-thermal electrons accelerated at the forward shock of the
bubble by its volume-integrated energy distribution $N_e(E)$ [GeV$^{-1}$] using a one-zone model, which obeys
\begin{equation}
  \frac{\partial N_e}{\partial t}
  = \frac{\partial}{\partial E}\Big[\,b(E)\,N_e\,\Big]
    - \frac{N_e}{t_{\rm esc}(E)} + Q_e(E) ,
  \label{eq:transport}
\end{equation}

where, $b(E)\equiv-\mathrm{d}E/\mathrm{d}t>0$. $Q_e(E)$  is the particle injection rate per unit energy interval and can be described as a single power law in energy:
\begin{equation}
    Q_e(E_e) \equiv \frac{d N_e}{d t \, d E_e} = K_e \, E_e^{-p_{\text{inj}}},
    \label{eq:electron_injection_rate}
\end{equation}
where $p_{\text{inj}}=2.2$ is the injected spectral index, and $K_e$ is the normalization constant. 

The differential injected power spectrum (or injected luminosity per unit energy interval), $d L_{\text{inj}} / d E_e$, is obtained by weighting the particle injection rate by the energy carried by individual electrons, $E_e$:
\begin{equation}
    \frac{d L_{\text{inj}}}{d E_e} = E_e \, Q_e(E_e) = K_e \, E_e^{1 - p_{\text{inj}}}.
    \label{eq:injected_luminosity_spectrum}
\end{equation}

The total injected leptonic power $L_{\text{inj}}$ integrated across the electron energy domain $[E_{e,\text{min}}, E_{e,\text{max}}]$ sets the absolute normalization $K_e$:
\begin{equation}
    L_{\text{inj}} = \int_{E_{e,\text{min}}}^{E_{e,\text{max}}} \frac{d L_{\text{inj}}}{d E_e} \, d E_e = K_e \int_{E_{e,\text{min}}}^{E_{e,\text{max}}} E_e^{1 - p_{\text{inj}}} \, d E_e,
\end{equation}
yielding the normalization constant:
\begin{equation}
    K_e = \frac{L_{\text{inj}} \cdot (2 - p_{\text{inj}})}{E_{e,\text{max}}^{2 - p_{\text{inj}}} - E_{e,\text{min}}^{2 - p_{\text{inj}}}}.
    \label{eq:normalization_constant}
\end{equation}
where $L_{\text{inj}}=10^{39}\rm \text{erg/sec} \,\times\frac{\xi_e}{10^{-2}}\frac{L_K}{10^{41} \text{erg/sec}}$, where $\xi_e$ is the fraction of the kinetic energy of the shock that goes to the CRe energy. We take the minimum and maximum energy to be 0.1 GeV and 20 TeV, respectively.  
In Equation \ref{eq:transport}, $t_{\rm esc}$ is  escape time, and $b(E)\equiv -\mathrm{d}E/\mathrm{d}t$ the energy-loss rate. At the energies of interest, the
losses are dominated by synchrotron and IC scattering,
\begin{equation}
  \begin{aligned}
  b(E) &= b_0 E^2 , \qquad
  b_0 = \frac{4\sigma_{\rm T}c}{3\,(m_e c^2)^2}\,\big(U_B + U_{\rm rad}\big)\\
      &\simeq 1.02\times10^{-16}
      \left(\frac{U_B + U_{\rm rad}}{\rm eV\,cm^{-3}}\right)
      {\rm GeV^{-1}\,s^{-1}} ,
  \end{aligned}
  \label{eq:losses}
\end{equation}
with $U_B = B^2/8\pi$ and $U_{\rm rad}$ the energy density of the target photon field. The
corresponding cooling time is $t_{\rm cool}(E) = 1/(b_0E)$. Equation~(\ref{eq:losses}) assumes
the Thomson regime.

\subsection{Steady state Solution}
 
In steady-state , with $\frac{\partial N_e}{\partial t} = 0$ we solve Equation~(\ref{eq:transport}). The solution is 

\begin{equation}
  N_e(E) = \frac{1}{b(E)}\int_E^{\infty} Q_e(E')\,
  e^{-\tau(E,E')}\,\mathrm{d}E' ,
  \label{eq:A_steady}
\end{equation}
\begin{equation}
  \tau(E,E') = \int_E^{E'}\frac{\mathrm{d}E''}{b(E'')\,t_{\rm esc}(E'')} .
  \label{eq:A_tau}
\end{equation}
Because $\mathrm{d}t = \mathrm{d}E''/b(E'')$ along a cooling trajectory,
$\tau = \int\mathrm{d}t/t_{\rm esc}$ is the number of escape times elapsed while cooling from
$E'$ to $E$. The factor $e^{-\tau}$ is therefore the survival probability. 
 
For $b=b_0E^2$ and $t_{\rm esc}^{-1} = t_{\rm adv}^{-1} + t_{\rm diff}^{-1}(E)$, with
$t_{\rm adv}$ constant and $t_{\rm diff} = t_{\rm diff,0}(E/E_0)^{-\delta}$,\footnote{We model escape from the acceleration region with a diffusion time $t_{\rm diff}=R^2/4D(E)$, where the numerical prefactor is uncertain by a factor of a few.} 
\begin{equation}
  \tau = \tau_{\rm adv}+\tau_{\rm diff},
\end{equation}
where
\begin{align}
  \tau_{\rm adv}(E,E') &= \frac{1}{b_0 t_{\rm adv}}\int_E^{E'}\frac{\mathrm{d}E''}{E''^2}
     = \frac{1}{b_0 t_{\rm adv}}\Big(\frac{1}{E}-\frac{1}{E'}\Big),
  \label{eq:A_tauadv}\\
  \tau_{\rm diff}(E,E') &= \frac{1}{b_0 t_{\rm diff,0}E_0^{\delta}}
     \int_E^{E'}E''^{\,\delta-2}\,\mathrm{d}E'' \nonumber\\
     &= \frac{E^{\delta-1}-E'^{\,\delta-1}}{(1-\delta)\,b_0\,t_{\rm diff,0}\,E_0^{\delta}}
     \quad(\delta\neq1),
  \label{eq:A_taudiff}
\end{align}
and $\tau_{\rm diff} = \ln(E'/E)/(b_0t_{\rm diff,0}E_0)$ for $\delta=1$.

Now let the source switch on at $t=-t_{\rm age}$ and evaluate $N_e$ at $t=0$. An electron
injected at time $t'$ with energy $E'$ follows $\mathrm{d}E/\mathrm{d}t=-b(E)$. For Thomson
losses,
\begin{equation}
  \frac{1}{E} = \frac{1}{E'} + b_0\,\Delta t, \qquad \Delta t \equiv -t' ,
  \label{eq:A_traj}
\end{equation}

Therefore, with a finite age, an electron needs time $(\frac{1}{E} - \frac{1}{E'})/ b_0$ to cool from $E'$ to E. Requiring this to be less than $t_{age}$ gives $E'\le E/(1 - b\,E\,t_{age})$. If $t_{age}/t_{cool}>1$, even the most energetic electrons have had time to cool down to E, so the limit returns to E$_{max}$.

\begin{equation}
  N_e(E) = \frac{1}{b_0E^2}\int_{E}^{E_{\rm up}(E)}Q_e(E')\,
  e^{-\tau(E,E')}\,\mathrm{d}E' .
  \label{eq:A_age}
\end{equation}
where,
\begin{equation}
  E_{\rm up}(E) =
  \begin{cases}
    E/(1-E/E_{\rm br}), & E<E_{\rm br},\\
    E_{\rm max}, & E\ge E_{\rm br},
  \end{cases}
\end{equation}
with $E_{\rm br}=1/(b_0t_{\rm age})$, being the cooling-break energy, which sets the maximum energy the accelerated electrons can be cooled down to. This is shown by the intersection of cooling time and age in Figure \ref{fig:timescale}. We consider shock injection timescale $t_{\rm age}$ to be $\sim7$ Myr, taken from \cite{Churazov2026}.

\subsection{IC emission from primary CR electrons}
\label{subsec:photon_spectrum}

 To account for radiative losses, the emitted Inverse Compton (IC) differential luminosity, $d L_{\text{IC}} / d E_e$, is modified by the energy-dependent escape/cooling efficiency:
\begin{equation}
    \frac{dL_{\mathrm{IC}}}{dE_e} = b_{\mathrm{IC}} E_e^2 N_e(E_e)
    \label{eq:emitted_ic_luminosity}
\end{equation}

where $b_{IC} = \frac{4\sigma_{\rm T}c\,U_{\rm rad}}{3\,(m_e c^2)^2}$. In the Thomson scattering regime, relativistic electrons with Lorentz factor $\gamma = E_e / (m_e c^2)$ upscatter ambient seed photons of mean energy $\epsilon_0$ to an average scattered photon energy $E_\gamma$:
\begin{equation}
    E_\gamma = \frac{4}{3} \gamma^2 \epsilon_0 = \frac{4}{3} \left( \frac{E_e}{m_e c^2} \right)^2 \epsilon_0.
    \label{eq:thomson_mapping}
\end{equation}

By applying differential energy conservation across corresponding energy intervals, $d L_{\text{IC}} / d E_\gamma \cdot d E_\gamma = d L_{\text{IC}} / d E_e \cdot d E_e$, the differential photon luminosity spectrum $d L_{\text{IC}} / d E_\gamma$ is related to the electron power spectrum via the transformation Jacobian:
\begin{equation}
    \frac{d L_{\text{IC}}}{d E_\gamma} = \frac{d L_{\text{IC}}}{d E_e} \left| \frac{d E_e}{d E_\gamma} \right|.
    \label{eq:jacobian_transformation}
\end{equation}

Differentiating Equation~\ref{eq:thomson_mapping} with respect to $E_\gamma$ yields the Jacobian $d E_e / d E_\gamma = \frac{1}{2} (E_e / E_\gamma)$. Substituting Equation~\ref{eq:emitted_ic_luminosity} into Equation~\ref{eq:jacobian_transformation} gives:
\begin{equation}
    \frac{d L_{\text{IC}}}{d E_\gamma} = \frac{d L_{\text{IC}}}{d E_e} \cdot \left( \frac{1}{2} \frac{E_e}{E_\gamma} \right) .
    \label{eq:dL_dEg}
\end{equation}

Assuming isotropic emission from a source at distance $D$, the differential energy flux per photon energy interval $d F / d E_\gamma$ observed at Earth is:
\begin{equation}
    \frac{d F}{d E_\gamma} = \frac{1}{4 \pi D^2} \frac{d L_{\text{IC}}}{d E_\gamma}.
    \label{eq:flux_density}
\end{equation}

For an emission region spanning a solid angle $\Omega$, the differential specific intensity $d I / d E_\gamma$ is given by:
\begin{equation}
    \frac{d I}{d E_\gamma} = \frac{1}{\Omega} \frac{d F}{d E_\gamma} = \frac{1}{4 \pi D^2 \Omega} \frac{d L_{\text{IC}}}{d E_\gamma}.
    \label{eq:specific_intensity}
\end{equation}

Finally, the Spectral Energy Distribution (SED) represented in standard intensity units  simplifies to:
\begin{equation}
    I_E = E_\gamma \frac{d I}{d E_\gamma} = \frac{E_\gamma}{4 \pi D^2 \Omega} \frac{d L_{\text{IC}}}{d E_\gamma}.
    \label{eq:spectral_energy_distribution}
\end{equation}

\begin{figure}
    \centering
    \includegraphics[width=\linewidth]{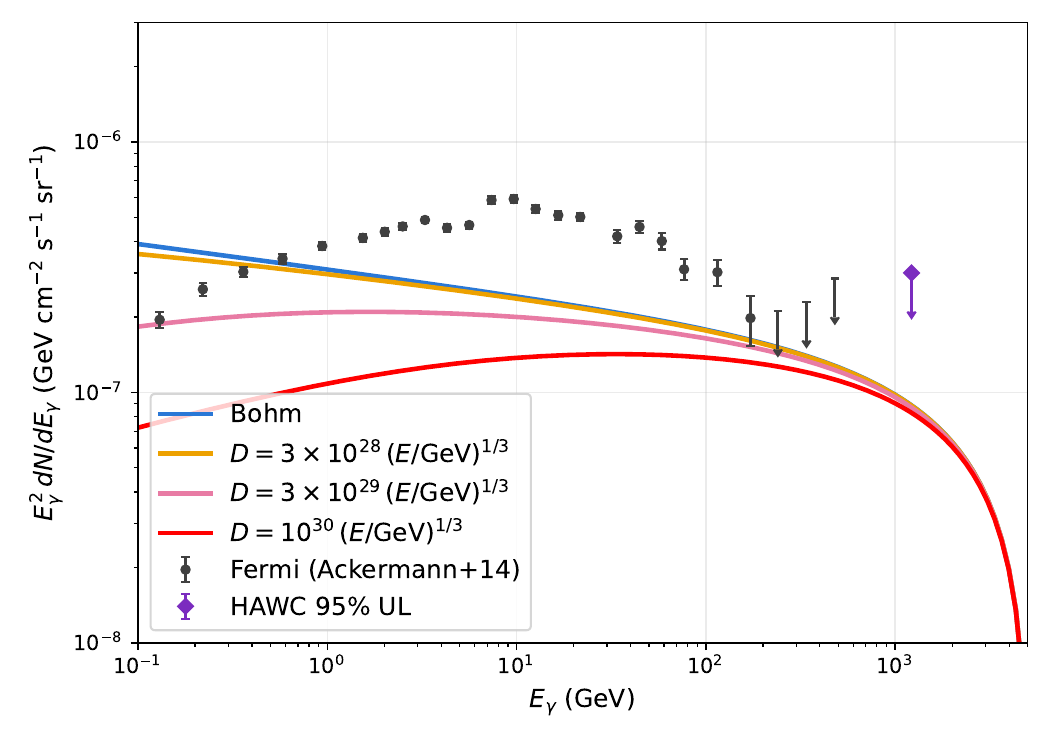}
    \caption{IC spectrum from eROSITA bubble shock with data from Fermi and \mrtext{HAWC} \citep{Ackermann2014,PhysRevD.92.021301}  for different diffusion models.}
    \label{fig:IC_spec}
\end{figure}
\subsection{Bubble Volume-Averaged IC spectrum}
To bracket the uncertain transport of the electrons once they leave the shock, we
consider two limiting forms of the diffusion coefficient. In the first, the
turbulence behind the shock remains strong, and we adopt Bohm diffusion,
$D_{\rm B}=\eta\,r_{\rm L}c/3\simeq3.3\times10^{22}\,\eta\,(E/{\rm GeV})
(B/\mu{\rm G})^{-1}$~cm$^2$~s$^{-1}$ with $\eta=1$. This is the same diffusion coefficient that enables acceleration to $E_{\max}$. In the second, the turbulence
decays away from the shock, and the electrons diffuse as in the Galactic halo, with $D=D_0\,(E/{\rm GeV})^{1/3}$ and $D_0=3\times10^{28}$~cm$^2$~s$^{-1}$, typical of
Galactic cosmic-ray propagation. Larger values,
$D_0=3\times10^{29}$ and $10^{30}$~cm$^2$~s$^{-1}$, represent increasingly
efficient escape. 

In Figure \ref{fig:IC_spec}, we plot the bubble volume-averaged IC spectrum for different diffusion cases along with observational points from Fermi \citep{Ackermann2014} and \mrtext{HAWC} \citep{PhysRevD.92.021301}. For Bohm-like transport and galactic-like transport with $D_0=3\times10^{28}$~cm$^2$~s$^{-1}$, the predicted IC emission exceeds the Fermi-bubble intensity at $E_\gamma\lesssim1$~GeV for $L_{\rm inj}=10^{39}$~erg~s$^{-1}$. For these cases, the electrons responsible for the emission at $E_\gamma\lesssim1$~GeV ($E_e\simeq200$--400~GeV) cool before they can diffuse out of the bubble, $t_{\rm cool}<\min[t_{\rm age},\,t_{\rm diff}]$, and are therefore
calorimetric within the bubble. The IC luminosity is then fixed by the injected power and by \mrtext{its fraction} of radiated through IC: $L_{\rm IC}\simeq f_{\rm IC}L_{\rm inj}$ with
$f_{\rm IC}=U_{\rm rad}/(U_B+U_{\rm rad})\simeq0.6$ for our fiducial field.
\mrtext{Consistency with the observed Fermi-bubble intensity at $E_\gamma\lesssim1$~GeV therefore requires} either
$L_{\rm inj}\lesssim5\times10^{38}$~erg~s$^{-1}$, i.e. $\xi_e\lesssim5\times10^{-3}$ for
$L_K\simeq10^{41}$~erg~s$^{-1}$, or a stronger magnetic field,
$B\gtrsim5\,\mu$G, which diverts more of the electron energy into synchrotron
emission. Alternatively, for efficient diffusion,
$D_0\gtrsim3\times10^{29}$~cm$^2$~s$^{-1}$, the diffusion time becomes comparable to or shorter than the cooling time. The electrons are then no longer calorimetric within the bubble: they escape before radiating most of their energy, and the reduced bubble-averaged IC emission remains below Fermi data points. At higher energies, $E_\gamma\gtrsim100$~GeV, all transport models converge, since the $\gtrsim5$~TeV electrons responsible for this emission cool before they can diffuse away from the shock for all the diffusion cases. Their emission is therefore independent of the diffusion coefficient. In this range, all models lie below the Fermi-LAT measurements and upper limits of the Fermi bubbles \citep{Ackermann2014} and the HAWC upper limit at 1.2~TeV \citep{PhysRevD.92.021301}. 

\mrtext{Note that the GeV emission of the Fermi bubbles is generally attributed to CR energized by activity at the galactic centre, either star formation activity or a past black-hole outburst \citep[e.g.][]{Su2010,Crocker2011}, and can be fitted by either leptonic or hadronic models \citep{Ackermann2014, Abe2017}. Our model is not intended to reproduce this emission, as our acceleration mechanism is different. However,  since every line of sight through the Fermi bubbles also crosses the eROSITA shell, the measured Fermi-bubble intensity serves only as an upper bound on the contribution of electrons accelerated at the eROSITA forward shock. The two populations differ, however, at the highest energies. Leptonic fits to the Fermi-bubble spectrum require an electron cutoff at $\simeq1$~TeV \citep{Ackermann2014}, consistent with severe radiative losses: TeV electrons cool within $\lesssim1$~Myr in the inner galaxy, much faster than they can be transported several kpc from the Galactic Centre. Electrons that radiate at $\sim$TeV energies at high latitudes must therefore be accelerated in situ, and the eROSITA forward shock is a natural site. In our model the high-energy cutoff has a different origin: it is set by the maximum energy attainable at the forward shock, where the acceleration time
equals the radiative cooling time, which gives $E_{\max}\simeq20$~TeV and, for IC scattering on the CMB, a photon cutoff at
$\simeq1$~TeV. However, we note that hadronic emission from centrally injected protons is not subject to this limit and is instead constrained by the HAWC upper limits \citep{PhysRevD.92.021301, Abe2017}. Therefore, the cleanest test of shock-accelerated CR electrons is the TeV emission along the eROSITA shock.}


\begin{figure}
    \centering
    \includegraphics[width=\linewidth]{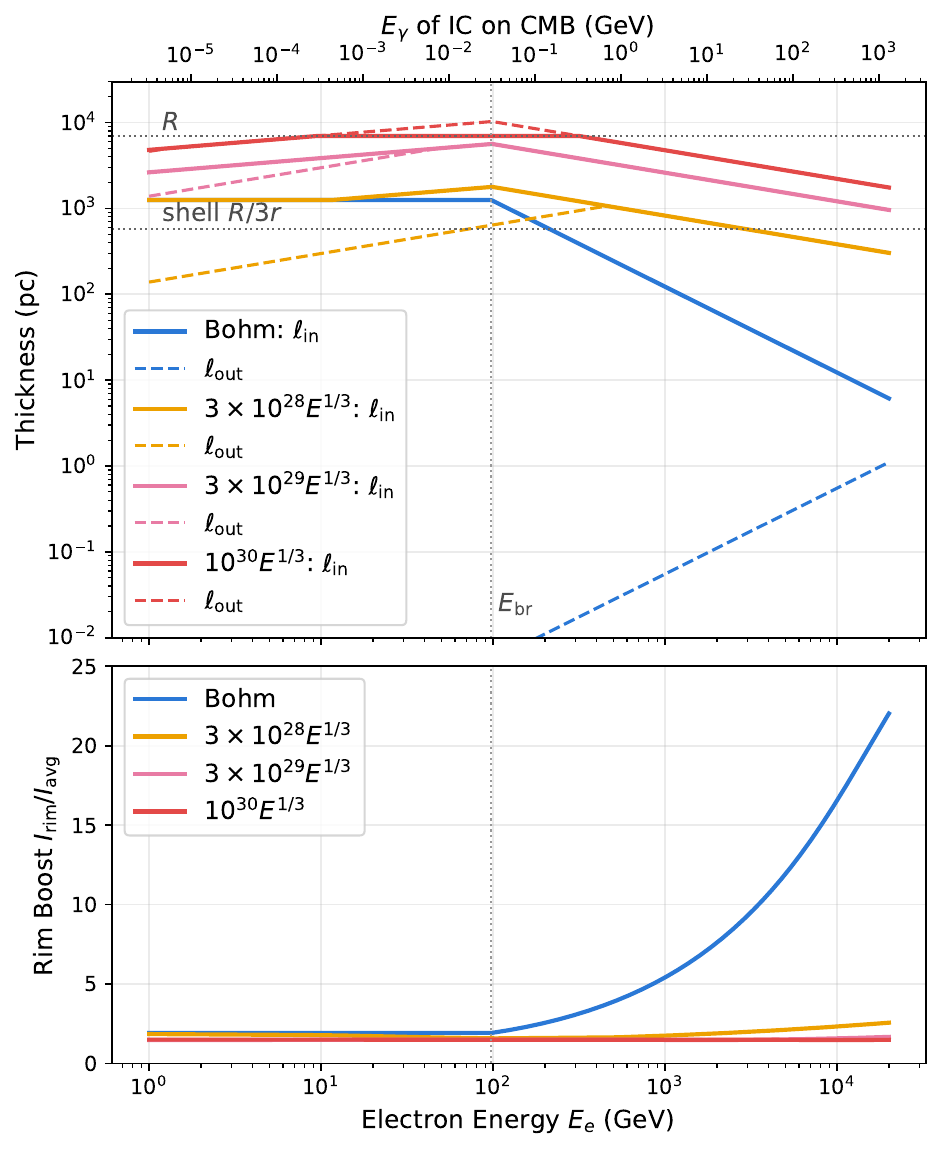}
    \caption{\textit{Top:} Variation in IC emission thickness with CR electron energies for different diffusion coefficients. Vertical line  denotes $E_{\rm br}=1/(b_0t_{\rm age})$, the cooling-break energy. Horizontal lines for R is the radius of the bubble, and R/3r is the swept-up shell radius, where r=4 is the shock compression ratio.\textit{Bottom:} Rim boosting of the IC intensity as a function of CR electron energy for different diffusion coefficients.}
    \label{fig:thickness}
\end{figure}
\subsection{Limb brightening of a thin emitting shell}
Above $\sim200$~GeV the electrons cool before they can diffuse away. The spatial extent of the IC emission is set by the
transport and cooling of the electrons after they leave the shock. Electrons of energy $E_e$ radiate for a time $t_{\rm eff}=\min[t_{\rm cool}(E_e),\,t_{\rm age}]$, during which
they are advected and diffuse away from the shock. Downstream, both processes move
them deeper into the bubble, up to a distance $\ell_{\rm in}$
(Eq.~\ref{eq:lin_approx}). Upstream, diffusion is opposed by the inflowing gas,
which confines them within $\ell_{\rm out}$ (Eq.~\ref{eq:lout_approx}) outside the bubble. The emission
at energy $E$ therefore comes from a layer of thickness
$\ell(E)=\ell_{\rm in}+\ell_{\rm out}$ straddling the shock where,   
\begin{equation}
  \ell_{\rm in} \simeq \max\!\left[\frac{v_{\rm sh}}{r}\,t_{\rm eff},\;
  \sqrt{D\,t_{\rm eff}}\,\right] .
  \label{eq:lin_approx}
\end{equation}
and,
\begin{equation}
  \ell_{\rm out} \simeq \min\!\left[\frac{D}{v_{\rm sh}},\;
  \sqrt{D\,t_{\rm eff}}\,\right] .
  \label{eq:lout_approx}
\end{equation}
The total thickness of the emitting layer is $\ell=\ell_{\rm in}+\ell_{\rm out}$. We show the variation in the thickness of the emission in Figure \ref{fig:thickness} with the energy of the electrons for different diffusion coefficients. 
Above the cooling break, $t_{\rm eff}=t_{\rm cool}\propto E^{-1}$, so $\ell$
decreases with energy.

For Bohm diffusion ($D\propto E$) the diffusive length
$\sqrt{D\,t_{\rm cool}}$ is independent of energy, $\simeq5$~pc for our fiducial
parameters, and the advective length $(v_{\rm sh}/r)\,t_{\rm cool}\propto E^{-1}$
dominates up to $E_{\max}$ and amounts to $\sim10$~pc for the $\sim20$~TeV electrons. However, for Galactic-like diffusion ($D\propto E^{1/3}$),
$\ell\propto E^{-1/3}$ and amounts to $\sim0.6$~kpc for the $\sim20$~TeV electrons
that produce $\sim1$~TeV photons. The TeV emission is therefore concentrated
towards the shock, whereas below $E_{\rm br}$ ($t_{\rm eff}=t_{\rm age}$) the
electrons fill a layer comparable to the swept-up shell, $\Delta R\simeq R/3r$, where $r=4$ is shock compression ratio and $R$ is the radius of the bubble.

We approximate the TeV-emitting electrons as filling a spherical shell between
$R_i = R-\ell$ and $R$ with uniform volume emissivity $j$. The total luminosity is
\begin{equation}
  L = j\,\frac{4\pi}{3}\left(R^3-R_i^3\right).
  \label{eq:L_shell}
\end{equation}
For optically thin emission, the specific intensity along a line of sight is
$I = (4\pi)^{-1}\int j\,\mathrm{d}s$. A line of sight at impact parameter $b$
(projected distance from the bubble centre) crosses the shell over a path length
\begin{equation} 
\begin{aligned}
    s(b) &= 2 \left[\sqrt{R^2-b^2}-\sqrt{R_i^2- b^2}\,\right] , b < R_i, \\
    &= 2\sqrt{R^2-b^2},  R_i \le b \le R ,
\label{eq:path}
\end{aligned}
\end{equation}

so that $I(b) = j\,s(b)/4\pi$. For $b<R_i$ the path length increases with $b$,
since the line of sight runs increasingly tangent to the shell, while for $b>R_i$
it decreases to zero at $b=R$. The intensity therefore peaks for the line of sight
grazing the inner edge of the shell, $b=R_i$:
\begin{equation}
  I_{\rm rim} = \frac{j}{4\pi}\,2\sqrt{R^2-R_i^2} .
  \label{eq:Irim}
\end{equation}
The intensity averaged over the projected bubble, $\Omega=\pi R^2/d^2$, is the flux
$F=L/4\pi d^2$ divided by the solid angle,
\begin{equation}
  \langle I\rangle = \frac{F}{\Omega} = \frac{L}{4\pi^2R^2} ,
  \label{eq:Iavg_shell}
\end{equation}
independent of distance for $d\gg R$. Combining
Eqs.~(\ref{eq:L_shell})--(\ref{eq:Iavg_shell}), the limb-brightening factor is
\begin{equation}
  \begin{aligned}
  \mathcal{B} \equiv \frac{I_{\rm rim}}{\langle I\rangle}
  &= \frac{2j\sqrt{R^2-R_i^2}}{4\pi}\cdot
     \frac{4\pi^2R^2}{j\,\frac{4\pi}{3}\left(R^3-R_i^3\right)} \\[4pt]
  &= \frac{3}{2}\,\frac{R^2\sqrt{R^2-R_i^2}}{R^3-R_i^3} .
  \end{aligned}
  \label{eq:boost_exact}
\end{equation}
For a thin shell, $\ell\ll R$, we have $R^2-R_i^2\simeq2R\ell$ and
$R^3-R_i^3\simeq3R^2\ell$.
Therefore, the limb is brightened by $\simeq\sqrt{R/2\ell}$: a factor $\sim2$--3 for
Galactic-like diffusion ($\ell\sim0.6$~kpc) and $\sim10$ for Bohm diffusion
($\ell\sim20$~pc). Therefore, the rim intensity for energies greater than 0.5 TeV is $\sim5\times10^{-7}-10^{-6}$~GeV~cm$^{-2}$~s$^{-1}$~sr$^{-1}$, which might be detected by the Cherenkov Telescope Array Observatory (CTAO-South) \citep{Celli2024}. 

Its detectability, however, depends sensitively on the maximum electron energy and on the shape of the spectral cutoff. E$_{\rm max}$ increases with the shock velocity, the magnetic
field, and shock luminosity. Finally, we have adopted a sharp cutoff at $E_{\max}$, whereas loss-limited diffusive shock acceleration predicts a more gradual turnover with an exponential cutoff. The increase in $E_{\max}$ and the gradual turnover would further enhance the emission near and above 1 TeV and increase the detectability. \mrtext{Its detectability also depends on whether the rim can be resolved. Adopting a distance of $\sim10$~kpc to the limb, a emitting layer of $\ell\simeq20$~pc due to Bohm-like diffusion subtends $\theta\simeq\ell/d\simeq0.11^\circ$, while a layer of $\ell\simeq0.6$~kpc due to Galactic-like diffusion subtends $\simeq3.4^\circ$. The angular resolution of CTAO (68\% containment radius) is $\simeq0.1^\circ$ at 100~GeV and $\simeq0.02$--$0.03^\circ$ above 1~TeV \citep{CTAO2017, CTAO2019}. The rim due to Bohm-like diffusion is therefore at the resolution limit at $\sim100$~GeV, but resolved by a factor of a few at TeV energies. The layer due to Galactic-like diffusion is easily resolved at all energies and still fits within a single CTAO field of view. The width of a TeV edge coincident with the eROSITA X-ray shock, $\sim0.1^\circ$ versus several degrees, would thus discriminate between inefficient (Bohm-like) and efficient diffusion behind the shock. This diagnostic is, however, specific to the Milky Way with CTAO. At the distance of M31 ($\simeq0.78$~Mpc), a Bohm-like rim subtends only $\simeq5''$, a Galactic-like layer $\simeq0.04^\circ$, and the entire bubble ($R\simeq7$~kpc) spans only a few resolution elements. In more distant starburst galaxies, the bubbles would be entirely unresolved and any contribution from the outflow shock would be overwhelmed by the TeV emission of the star-forming region.}
\section{Discussion and Conclusions}
\label{sec:conclusions}
Given the ubiquity of feedback-driven bubbles identified across the Milky Way, nearby disk galaxies, and massive elliptical galaxies, understanding their capability to act as extended CR accelerators is central to high-energy astrophysics. In this work, we investigated the acceleration and transport of relativistic CR electrons at the expanding forward shocks bounding these giant structures, adopting the empirical shock parameters derived for the South-Eastern shell of the eROSITA bubbles by \citet{Churazov2026}. We find that standard DSA at the forward shock ($v_{\mathrm{sh}} \sim 700\text{ km s}^{-1}$) can efficiently energize CR electrons up to $E_{\mathrm{max}} \sim 20\text{ TeV}$. Through Inverse Compton (IC) scattering off the CMB, these primary electrons produce non-thermal $\gamma$-ray emission extending directly into the TeV band. 

When evaluating the volume-averaged emission of the bubble, we demonstrate that the highest-energy $\gamma$-ray spectrum becomes independent of spatial diffusion as fast radiative cooling dominates over spatial escape at high energies for all diffusion coefficients. The resulting predicted emission is in good agreement with the measured high-energy upper limits of the Fermi bubbles and \mrtext{HAWC}. However, lower-energy $E_\gamma\lesssim1$~GeV spectra favor higher diffusion $D_0\gtrsim3\times10^{29}$~cm$^2$~s$^{-1}$, which is similar to the upper limit of the effective diffusion coefficient obtained by \citep{Butsky2023} using COS-Halos observations at a similar radius. 

Crucially, because multi-TeV electrons cool rapidly before they can advect or diffuse into and out of the bubble, their emission is strictly confined to a thin boundary layer of width of $\lesssim1$kpc around the shock, depending on the diffusion coefficients. This spatial localization prevents geometric dilution, substantially boosting the projected surface brightness and edge-to-center contrast along the shock rim. We conclude that this limb-brightened TeV shell presents a promising morphological target for the CTAO-South, and a clean observational signature to test diffuse shock acceleration of cosmic rays in these feedback-driven bubbles.

\section*{acknowledgements}
M.R. acknowledges support from the Center for Cosmology and Particle Physics (CCAPP) fellowship at The Ohio State University. M.R. thanks Todd Thompson for the useful discussions and suggestions. M.R. thanks Stephanie Tonnesen, Smita Mathur and Biman B. Nath for reading the manuscript and for helpful comments that improved its clarity.

\label{lastpage}
\bibliography{main}
\bibliographystyle{aasjournal}
\end{CJK}
\end{document}